\documentclass[nofootinbib,twocolumn]{revtex4-2}

\usepackage[usenames,dvipsnames]{color}
\usepackage{amsfonts,amssymb,amsmath,amsthm}
\usepackage{bm}
\usepackage{bbm}
\usepackage[a4paper]{geometry}
\usepackage{graphicx}
\usepackage{mathrsfs}
\usepackage{hyperref,slashed}

\definecolor{darkblue}{rgb}{0,0,.7}
\newcommand{\cdblue}{\color{darkblue}}
\newcommand{\eps}{\varepsilon}

\DeclareMathOperator{\Tr}{Tr}
\DeclareMathOperator{\tr}{tr}

\newcommand{\matid}{\mathbb{I}}

\begin{document}

\title{Higgs model induced by quantum fluctuations of fermionic matter fields}

\author{Petr Jizba and V\'{a}clav Zatloukal}
\affiliation{Department of Physics, Faculty of Nuclear Sciences and Physical Engineering,\\
Czech Technical University in Prague, B\v{r}ehov\'{a} 7, 115 19 Praha 1, Czech Republic}

\begin{abstract}

We consider fermions coupled to bosonic background fields, which are treated throughout as classical, and employ the
heat kernel expansion of the fermionic determinant, truncated at the lowest orders (weak and slowly varying backgrounds),
to supply effective dynamics to the bosons. In particular, for the leptonic sector of electroweak theory we show that the
fermionic Lagrangian (with standard coupling to scalar and gauge fields) induces gauge kinetic terms as well as the Higgs
Lagrangian, i.e., the scalar kinetic term and the Mexican-hat potential. The chiral nature of the couplings turns out to be
essential, since the gauge and scalar sectors are then generated by the same fermion loop. The induced parameters are
determined by the fermionic sector and by the ultraviolet and infrared regulators; at leading logarithmic accuracy the
regulators drop out of the ratios of the induced couplings, which can therefore be read as conditions on the
couplings at the cutoff scale. For one generation of leptons we find
$\sin^2\theta_W=1/4$ and $\lambda=16\pi\alpha/3\simeq0.12$, where $\lambda$ is the Higgs quartic coupling. These values are
close to the experimental values 0.24 and 0.13 For several generations $\sin^2\theta_W=1/4$ persists, whereas $\lambda$ depends on the mass hierarchy
of the fermions.

\end{abstract}

\maketitle

\section{Introduction}

In 1967, Sakharov~\cite{Sakharov1967} pointed out that Einstein's gravitational dynamics can be understood as a result of
quantum fluctuations of the matter fields. In other words, rather than being postulated, the Einstein--Hilbert action is
induced by the quantum matter~\cite{Visser2002,Adler1982,Chaichian2019}. The same situation occurs in electromagnetism,
where quantum fluctuations of the matter sector give rise to the Maxwell kinetic term~\cite{Zeldovich1967}, in line with
Bjorken's earlier idea that the photon might be a collective excitation of the fermionic vacuum~\cite{Bjorken1963}. In both
cases, the background fields become dynamical simply by properly taking into account the quantum nature of the matter. It is
useful to think of the matter vacuum as a polarizable medium where the induced action is nothing but its response to the
background.

On the technical level, the induced effective action of a background field is obtained by calculating the fluctuation
determinant by means of the heat-kernel method and the Seeley--DeWitt expansion~\cite{Vassilevich2003}, whose underlying
proper-time method was developed by Fock and Schwinger~\cite{Fock1937,Schwinger1951} and later extended to curved
spacetime by DeWitt~\cite{DeWitt1965}. This asymptotic expansion provides not only the standard
kinetic terms of the background fields ($\sqrt{g}R$ for gravity, and $-\frac14F_{\mu\nu}F^{\mu\nu}$ in the case of
electromagnetism), but also further higher-order correction terms. An important point to emphasize is that the parameters
of the induced kinetic terms are deduced from the parameters of the matter-field Lagrangian, rather than being put in by
hand. The relation is not completely straightforward, as it also involves ultraviolet and infrared regulators and details
of the matter sector. Nevertheless, it can provide some clues for the particular numerical values of physical constants.
For instance, the fine-structure constant $\alpha$ is expressible in terms of the ultraviolet cutoff~\cite{Zeldovich1967}
(commonly placed at the order of the Planck mass) and the masses and charges of the elementary charged fermions.

The Higgs sector of the Standard Model is a natural next candidate to explore. Its Mexican-hat potential, with a negative
mass-squared term and a quartic coupling, is simply put in by hand, and its origin is among the least
understood parts of the theory. Attempts to derive it from fermions have a long history. In the Nambu--Jona-Lasinio
model~\cite{NJL1961}, a scalar field emerges as a fermion bilinear and its kinetic term is generated entirely by fermion
loops, a requirement known as the compositeness condition~\cite{Eguchi1976,Kikkawa1976}. Applied to the top quark, this
leads to top-condensation models~\cite{MTY1989,BHL1990} (reviewed in~\cite{HillSimmons2003}), which in their minimal
versions typically yield a top quark and a Higgs boson heavier than observed. Let us note that all these approaches rest
on an attractive four-fermion interaction.

In this article we take a more economical route. We consider fermionic matter in four-dimensional flat spacetime, coupled
via minimal coupling to a background chiral non-Abelian gauge field, and via chiral Yukawa coupling to a background scalar
field. Initially, the background fields are non-dynamical functions of spacetime points, and no four-fermion interaction is
present. From the initial fermionic Lagrangian we obtain, at the lowest orders of the heat-kernel expansion, induced
dynamics for the gauge fields (standard gauge kinetic terms), as well as for the scalar field, reproducing the non-Abelian
Higgs model, i.e., the Higgs potential together with a minimally coupled kinetic term for the scalar field. The chiral
nature of the fermionic couplings turns out to be crucial. It makes the scalar field transform non-trivially under the gauge
group, and, in addition, since the gauge and scalar sectors are generated by the same fermion loop, their parameters are tied together.

A distinct feature of the induced-dynamics viewpoint is that the bosonic fields are regarded as classical. They are classical
functions that characterize the background in which the fermions live, and their own quantum fluctuations are not included.
This is the standard approximation when many fermionic species contribute, since boson loops are then suppressed by the
inverse number of species~\cite{tHooft1974}. In this connection it is instructive to recall the Ginzburg--Landau theory of
superconductivity~\cite{GL1950}, which Gor'kov~\cite{Gorkov1959} derived from the microscopic fermionic theory by an
analogous gradient expansion: the order parameter acquires its gradient terms, its potential and its minimal coupling to the
gauge field from the fermions. In the same spirit, the mean-field character of the Ginzburg--Landau theory, i.e., the neglect
of order-parameter fluctuations, is justified when many fermions contribute within a coherence volume. Similar emergence of
gauge fields and effective gravity from fermionic vacua is known in condensed matter theory~\cite{Volovik2003}. In our reasoning, we restrict
ourselves to the modulus of the determinant (even if its phase might carry topological terms and anomalies~\cite{Ball1989}), and we
neglect quarks and strong interactions, which would change the numerical values. Let us also note that coupling the
fermions to a curved background  metric generates the Einstein--Hilbert term~\cite{Sakharov1967}, so that all the bosonic fields,
gravitational, gauge and Higgs, could be viewed as induced by quantized fermionic matter.

The aim of this paper is to show that the whole bosonic sector of a chiral gauge theory with Yukawa couplings, i.e., the
Yang--Mills terms, the kinetic term of the scalar field (including its minimal coupling to the gauge field), its quartic
self-interaction and the symmetry-breaking mass term, can be induced by quantum fluctuations of the fermions alone, at the
lowest orders of the heat-kernel expansion. We also determine how the parameters of the induced terms are related to the
parameters of the fermionic action and to the regulators. More specifically, we ask three questions. (i) Which parts of the
non-Abelian Higgs Lagrangian are generated at the lowest orders of the heat-kernel expansion, and why is the chirality of
the fermionic couplings essential for this? (ii) Which relations among the gauge, Yukawa and quartic couplings follow once
the induced terms are required to coincide with the standard (canonically normalized) ones? (iii) How do these relations
depend on the content of the fermionic sector, in particular on the number of generations? Since the bosons remain
classical, answering these questions for the electroweak theory does not by itself provide a complete model. It does,
however, clarify which features of the electroweak sector can be understood as consequences of the fermionic matter.

The paper is organized as follows. In Section~\ref{sec:EffAction} we present the action of the fermionic matter in the
Euclidean regime (which we adopt throughout the paper) and introduce the notion of induced effective action, given by the
fermionic determinant. We also specify the chiral form of the background fields, and calculate the standard Laplace form of the operator in the determinant. In Section~\ref{sec:HeatKernel} we briefly review the heat-kernel method and the Seeley--DeWitt
expansion that will be employed in the text to approximate the fermionic determinant. In Section~\ref{sec:HiggsModel} we induce the Higgs model from the
chiral fermionic Lagrangian (the chiral nature turns out to be crucial for this purpose). Section~\ref{sec:Elweak} is
concerned with the electroweak theory for one generation of leptons, deriving relations between the parameters of the induced dynamics and the parameters of the
fermionic part of the Lagrangian.  Finally, in Section~\ref{sec:Conclusion}, we summarize our results and discuss their implications. Additional technical and expanded material is collected in
the five accompanying appendices.

\section{Fermionic action and fermionic determinant}
\label{sec:EffAction}

Our starting point is the Euclidean action for a fermionic field $\psi$ immersed in a background gauge field $\mathcal{A}_\mu(x)$ (which is non-Abelian in general), and in a matrix-valued scalar field $\mathcal{M}(x)$ \cite{Ball1989}: 
\begin{equation} \label{ActionFerm}
S
\ = \  -\int\!d^4x \, \bar{\psi} (\slashed{\mathcal{D}} \ + \  \mathcal{M}) \psi\, .
\end{equation}
Here $\slashed{\mathcal{D}} = \gamma_\mu \mathcal{D}_\mu$, where the covariant derivative $\mathcal{D}_\mu = \partial_\mu + \mathcal{A}_\mu$ satisfies $\mathcal{D}_\mu^\dag = -\mathcal{D}_\mu$. This action is a generalization of the fermionic action in Chap.\,19.2 of Ref.~\cite{ZinnJustin} to $x$-dependent mass matrices. We work in the Euclidean regime of quantum field theory, which is standard for the ensuing heat kernel expansion (allowing more rigorous treatment than the Lorentzian regime). Also, we adopt the natural units $\hbar = c = \eps_0 = 1$.

Euclidean approach to quantum field theory is developed in great detail in monograph~\cite{ZinnJustin}, from where we adopt relevant definitions, and notation conventions.
The Euclidean $\gamma$-matrices are Hermitian, and satisfy the Clifford algebra
\begin{align}
\{\gamma_\mu,\gamma_\nu\} \ = \ 2\delta_{\mu\nu}\, , 
\;\;\; (\mu,\nu \ = \  1,2,3,4)\, .
\end{align}
The chiral projectors are defined as
\begin{equation}
P_\pm 
\ = \  \frac{1}{2}(1 \ \pm \  \gamma_5)\,
,
\end{equation}
with
$\gamma_5  =   - \gamma_1\gamma_2\gamma_3\gamma_4$ (denoted by $\gamma_S$ in Ref.~\cite{ZinnJustin}). They are also Hermitian, and enjoy the property $P_\pm \gamma_\mu = \gamma_\mu P_\mp$.

It should be emphasized that the functions $\mathcal{M}$ and $\mathcal{A}_\mu$ combine both left- and right-chiral field components, and hence possess a  nontrivial structure on the spin space (i.e., they do not commute with the $\gamma$-matrices). Namely, we will assume the following chiral form:
\begin{eqnarray} \label{MAmu}
    &&\mathcal{M} \ = \  M^\dag P_- \ + \  M P_+\, ,
    \nonumber\\[2mm]
    &&\mathcal{A}_\mu \ = \  \mathcal{A}_\mu^L P_- \ + \  \mathcal{A}_\mu^R P_+\, ,
\end{eqnarray}
where now the functions $M$ and $\mathcal{A}_\mu^{L,R}$ are trivial identities on the spin space (they contain no $\gamma$ matrices), and $(\mathcal{A}_\mu^{L,R})^\dag = -\mathcal{A}_\mu^{L,R}$ to comply with our earlier assumption $\mathcal{D}_\mu^\dag = -\mathcal{D}_\mu$.
This nontrivial chiral structure turns out to be a crucial ingredient in the Higgs model's induction process below in Sections~\ref{sec:HiggsModel} and \ref{sec:Elweak}.

The dynamics of the background fields $\mathcal{A}_\mu$ and $\mathcal{M}$ arises from the fermionic quantum fluctuations, quantified by the determinant of the operator $\slashed{\mathcal{D}} + \mathcal{M}$. This supplies the effective action for the background fields (see \cite[Ch.\,18.9]{ZinnJustin}, \cite{ParkerToms} and \cite[Ch.\,12.1]{MukhanovWinitzki})
\begin{equation}
\widetilde{\Gamma} = - \ln\det (\slashed{\mathcal{D}} + \mathcal{M}) .
\end{equation}
The term ``one-loop effective action'' is often used, however, in our case the initial action~\eqref{ActionFerm} is quadratic in the fluctuating fermionic fields, so $\widetilde{\Gamma}$ is the full effective action, not just a one-loop contribution.

In fact, we shall only be concerned with the modulus of the determinant, and hence the real part of $\widetilde{\Gamma}$, given by
\begin{equation} \label{Gamma}
\Gamma \ = \  -\frac{1}{2} \ln\det D
\ = \  -\frac{1}{2} \Tr\ln D\, ,
\end{equation}
where
\begin{equation}
D \ = \  (\slashed{\mathcal{D}} + \mathcal{M})^\dag(\slashed{\mathcal{D}} + \mathcal{M})\, , 
\end{equation}
is a Hermitian operator.
(The phase of the determinant contributes interesting topological effects \cite{Ball1989}, which, however, are outside of the scope of this article.)

We will write $D$ in the ``Laplace form'' \cite{Vassilevich2003} (the
standardized form used in the Seeley--DeWitt expansion)
\begin{align} \label{LaplaceType}
D \ &= \ (-\mathcal{D}_\mu \gamma_\mu \ + \  \mathcal{M}^\dag)(\gamma_\nu \mathcal{D}_\nu \ + \  \mathcal{M})
\nonumber\\[2mm]
&= \ -\mathcal{D}_\mu \mathcal{D}_\mu \ - \  E\, ,
\end{align}
where, since
\begin{equation} \label{Mcondition}
\mathcal{M}^\dag \gamma_\mu \ = \  \gamma_\mu \mathcal{M}\, ,
\end{equation}
we identify
\begin{eqnarray} \label{Epart}
E \ &=& \  \frac{1}{2} \tilde{\sigma}_{\mu\nu} \mathcal{F}_{\mu\nu}
\ 
\nonumber\\[2mm]
&&+ \  \gamma_\mu \big( \partial_\mu \mathcal{M} + \widetilde{\mathcal{A}}_\mu \mathcal{M} - \mathcal{M} \mathcal{A}_\mu \big) \
\nonumber\\[2mm]
&&- \  \mathcal{M}^\dag \mathcal{M}\,  .
\end{eqnarray}
Here
\begin{equation}
\widetilde{\mathcal{A}}_\mu 
\ = \  \mathcal{A}_\mu^R P_- + \mathcal{A}_\mu^L P_+ 
\end{equation}
is the parity-conjugated gauge field,
\begin{eqnarray} \label{Fdef}
\mathcal{F}_{\mu\nu}
&=& [\mathcal{D}_\mu,\mathcal{D}_\nu]\nonumber \\[2mm]
&=& \partial_\mu \mathcal{A}_\nu \ - \  \partial_\nu \mathcal{A}_\mu \ + \  [\mathcal{A}_\mu, \mathcal{A}_\nu]\, ,~~~~~~
\end{eqnarray}
is the field strength corresponding to the gauge potential
 $\mathcal{A}_\mu$, and we have denoted 
\begin{equation}
\tilde{\sigma}_{\mu\nu} 
\ = \  \frac{1}{2} [\gamma_\mu,\gamma_\nu]\, ,
\end{equation}
in accordance with \cite[p.\,204]{ZinnJustin}. 
More explicitly, in terms of the chiral components from Eq.~\eqref{MAmu}, the expression for $E$ takes the form
\begin{eqnarray} \label{Epart2}
    E \ &=& \ \tfrac{1}{2} \tilde{\sigma}_{\mu\nu} (\mathcal{F}^L_{\mu\nu} P_- \ + \  \mathcal{F}^R_{\mu\nu} P_+)
    \nonumber\\[2mm]
    &&+ \ \gamma_\mu (D_\mu M)^\dag P_- \ + \  \gamma_\mu (D_\mu M) P_+
    \nonumber\\[2mm]
    &&- \ M M^\dag P_- \ - \  M^\dag M P_+ ,
\end{eqnarray}
where
\begin{align} \label{CovDerNonab}
    D_\mu M \ = \  \partial_\mu M \ + \  \mathcal{A}^L_\mu M \ - \  M \mathcal{A}^R_\mu\, ,
\end{align}
and the field intensities $\mathcal{F}^{L,R}_{\mu\nu}$ are given by expression~\eqref{Fdef} with $\mathcal{A}_\mu^{L,R}$ in place of $\mathcal{A}_\mu$.

Before discussing the Higgs model, let us overview the general method for approximating the induced effective action $\Gamma$ using the heat kernel expansion.

\section{Heat kernel expansion}
\label{sec:HeatKernel}

Let us now turn to Eq.~\eqref{Gamma}. With the help fo the Schwinger proper-time representation it can be recast into form (see, e.g.,~\cite{Vassilevich2003})
\begin{equation} \label{GammaHeatKernel}
\Gamma
 \ = \  \frac{1}{2} \int_{\Lambda^{-2}}^\infty \frac{ds}{s} e^{-s \mu^2} \Tr e^{-s D}\,  .
\end{equation}
Here, $\Lambda$ is a UV cutoff regulating the short-proper-time divergence as $s \rightarrow 0$, while $\mu$ is an IR regulator suppressing possible large-proper-time divergences as $s \rightarrow \infty$ associated with zero modes of $D$. The evaluation of $\ln D$ is thus reformulated in terms of the operator $e^{-sD}$, whose position-space matrix elements define the heat kernel of $D$.

For $D$ of the form given in Eq.~\eqref{LaplaceType}, with $E$ being a nondifferential operator, the trace of the heat kernel admits the following expansion
%
\cite{Vassilevich2003,Nepomechie1984}:
\begin{eqnarray}
&&\mbox{\hspace{-10mm}}\Tr\ \! [ \exp(-s D) ]\nonumber \\[2mm]
&&\mbox{\hspace{-10mm}}= \  \frac{1}{s^2} \Big(a_0 \ + \  s a_2 \ + \  s^2 a_4 \ + \  \mathcal{O}(s^3) \Big)\, ,
\end{eqnarray}
where the  coefficients $a_0, a_2$ and $a_4$ read
\begin{eqnarray} \label{aCoeff}
a_0(D)
&=& \int\!\frac{d^4x}{(4\pi)^2} \tr(1)\, ,\nonumber 
\\[2mm] 
a_2(D)
&=& \int\!\frac{d^4x}{(4\pi)^2} \tr(E)\, , \nonumber 
\\[2mm] 
a_4(D)
&=& \int\!\frac{d^4x}{(4\pi)^2}
\tr\Big(\frac{1}{2} E^2 + \frac{1}{12} \mathcal{F}_{\mu\nu} \mathcal{F}_{\mu\nu} \Big)\, .\nonumber \\
\end{eqnarray}
Here, $\tr(.)$ denotes the trace over the spinor and gauge (internal)
indices, and in $a_4$ we have omitted the total-derivative term
$\frac{1}{6}\tr\,\mathcal{D}_\mu^2 E = \frac{1}{6}\partial_\mu^2 \tr E$,
which does not contribute to  $\Gamma$.

The $s$-integration can be readily performed term by term with the help of Appendix~\ref{app:sInt}, giving
\begin{eqnarray} \label{IndAc}
\Gamma
\ & \approx & \ \underbrace{\frac{\Lambda^4}{4} a_ 0(D)}_{\Gamma_0} \ + \  \underbrace{\frac{\Lambda^2}{2} a_2(D)}_{\Gamma_2} \nonumber \\[2mm]&+& \  \underbrace{\Big(\ln\frac{\Lambda}{\mu}\Big) a_4(D)}_{\Gamma_4}\, .
\end{eqnarray}
The higher-order coefficients $a_6, a_8, \ldots$ give contributions suppressed by powers of $1/\mu^2$, so the truncation~\eqref{IndAc} is justified  when the relevant bosonic background fields are sufficiently weak and slowly varying on the scale set by $\mu$.
This approximation to the effective action in quantum field theory on curved spacetime is known as the Seeley--DeWitt expansion~\cite{DeWitt}. Here, we restrict ourselves to flat spacetime, which considerably simplifies the explicit expressions for the Seeley--DeWitt coefficients $a_2, a_4, \ldots$, while rendering $a_0$ field-independent. The latter contribution will be omitted in what follows.

\section{Induced Higgs model}
\label{sec:HiggsModel}

In order to evaluate the Seeley-De Witt coefficients~\eqref{aCoeff}, and hence the induced action~\eqref{IndAc}, we need to recall our expression~\eqref{Epart2}, and calculate traces over the internal space. Writing the trace operator as partial traces over the flavour and the spin degrees of freedom, $\tr(.) = \tr_F \tr_S(.)$, with $\tr_S 1 = 4$, and employing the formulas from Appendix~\ref{app:Gamma}, we find
\begin{align} \label{G2nonab}
    \Gamma_2  \ = \  - 2\Lambda^2 \int\!\frac{d^4x}{(4\pi)^2} \tr_F(M^\dag M)\, ,
\end{align}
and
\begin{eqnarray} \label{G4nonab}
    \Gamma_4 &=& \ln\frac{\Lambda}{\mu} \int\!\frac{d^4x}{(4\pi)^2}
    \Big[ 
    \nonumber\\[2mm]
    &&- \ \frac{1}{3} \tr_F(\mathcal{F}^L_{\mu\nu} \mathcal{F}^L_{\mu\nu} \ + \ \mathcal{F}^R_{\mu\nu} \mathcal{F}^R_{\mu\nu})
    \nonumber\\[2mm]
    &&+ \ \frac{1}{4} \tr_F(\mathcal{F}^L_{\mu\nu} \mathcal{F}^L_{\rho\sigma} \ - \ \mathcal{F}^R_{\mu\nu} \mathcal{F}^R_{\rho\sigma}) \eps_{\mu\nu\rho\sigma}
    \nonumber\\[2mm]
    &&+ \ 2 \tr_F\big((D_\mu M)^\dag (D_\mu M)\big) 
    \nonumber\\[2mm]
    &&+  \ 2 \tr_F\big((M^\dag M)^2\big)
    \Big]\, .
\end{eqnarray}
The role of the various induced terms is rather clear (and will become even clearer when we specify our considerations to the electromagnetic theory, Eq.~\eqref{GammaEM}, and the electroweak theory, Sec.~\ref{sec:Elweak}): 
\begin{itemize}
\item the $\Gamma_2$ part supplies the mass term of the scalar field;
\item the first term of $\Gamma_4$ is the kinetic term of the gauge field;
\item the second term is a topological term --- a pure divergence that will be omitted \cite[Ch.\,6.2]{Ramond};
\item the third term is the kinetic term for the scalar field that includes its minimal coupling to the gauge field;
\item and, finally, the fourth term is a quartic term that forms, together with the (``wrong-signed'') mass term of Eq.~\eqref{G2nonab}, the Mexican-hat-shaped Higgs potential. 
\end{itemize}
  
{\cdblue }

\subsection{Abelian Higgs model}
\label{sec:AbHiggs}

For simplicity, let us inquire what happens when the flavour space is one-dimensional, and the gauge field is Abelian. In Eq.~\eqref{MAmu}, let us take
\begin{eqnarray} \label{AbHiggsDef}
&&M  \ = \ h \varphi ,
\nonumber\\[2mm]
&&\mathcal{A}_\mu^{L,R}
\ = \ i q_{L,R} A_\mu ,
\end{eqnarray}
where $\varphi(x)$ is a complex scalar field, the parameter $h \in \mathbb{R}$ a Yukawa coupling constant, and $q_{L,R}$ are charges of the left/right chiral components of $\psi$.

The covariant derivative of Eq.~\eqref{CovDerNonab} is then reduced to 
\begin{equation}
    D_\mu \varphi
    \ = \  \partial_\mu \varphi \  + \  i q_\varphi A_\mu \varphi \, , 
\end{equation}
where $q_\varphi = q_L - q_R$ is the charge of the field $\varphi$, and the induced action is given by
\begin{align}
    \Gamma_2 \ = \  - 2 \Lambda^2 \int\!\frac{d^4x}{(4\pi)^2}
    h^2 \varphi^* \varphi\, ,
\end{align}
and (the topological term omitted)
\begin{eqnarray}
    \Gamma_4  &=& \ln\frac{\Lambda}{\mu} \int\!\frac{d^4x}{(4\pi)^2}
    \Big[ \frac{q_L^2 \ + \  q_R^2}{3} \ \! F_{\mu\nu} F_{\mu\nu}
    \nonumber\\[2mm]
    &+ & 2 h^2 (D_\mu \varphi)^* (D_\mu \varphi) \ + \  2 h^4 (\varphi^* \varphi)^2
    \Big]\, ,~~~~~~~~
\end{eqnarray}
where $F_{\mu\nu} = \partial_\mu A_\nu - \partial_\nu A_\mu$ is the field
strength corresponding to the Abelian gauge potential $A_\mu$.

In Appendix~\ref{app:IndEM} we discuss a simplified case (induced electrodynamics), where the scalar field is replaced by a constant, and calculate the value of the induced elementary charge, i.e., the value the elementary electric charge would have if the dynamics of the electromagnetic field were \emph{completely} induced by fermionic vacuum fluctuations.

\section{Electroweak theory}
\label{sec:Elweak}

In this section we employ the general non-Abelian theory of Sec.~\ref{sec:HiggsModel} in the realm of electroweak Standard model \cite{Horejsi} (see \cite[Ch.\,20.1.3]{ZinnJustin} for the Euclidean version). 

We consider  one generation of leptons, a lepton $\ell$ and its corresponding neutrino $\nu$, described by the fermionic field
\begin{align}
    \psi = \begin{pmatrix}
        \nu \\ \ell
    \end{pmatrix} .
\end{align}
We parametrize the matrix scalar field in Eq.~\eqref{MAmu} with a two-component complex scalar field $\Phi$, and a pair of Yukawa couplings $h_\nu, h_\ell \in \mathbb{R}$: 
\begin{eqnarray} \label{Melweak}
    \mbox{\hspace{-4mm}}M = \begin{pmatrix}
        h_\nu \tilde{\Phi} & h_\ell \Phi 
    \end{pmatrix} 
    ,\quad\text{where}\quad
    \tilde{\Phi}
    = i\tau^2 \Phi^* .
\end{eqnarray}
The two chiral components of the gauge field are defined
\begin{eqnarray} \label{Aelweak}
    \mathcal{A}^L_\mu
    &=& i g' Y_L \matid \, B_\mu \ + \  i g A_\mu^a \frac{\tau^a}{2}\, ,
    \nonumber\\[2mm]
    \mathcal{A}^R_\mu
    &=& i g' \left(\begin{smallmatrix}
        Y_R^{\nu} & 0 \\[1mm]
        0 & Y_R^{\ell} 
    \end{smallmatrix}\right)
    B_\mu\, ,
\end{eqnarray}
where $\tau^a$ are the Pauli matrices, and $\matid$ denotes the identity matrix. The corresponding field intensities read
\begin{eqnarray}
    \mathcal{F}^L_{\mu\nu}
    &=& i g' Y_L \matid B_{\mu\nu} \ + \  i g A^a_{\mu\nu} \frac{\tau^a}{2}\, ,
    \\[2mm]
    \mathcal{F}^R_{\mu\nu}
    &=& i g' \left(\begin{smallmatrix}
        Y_R^{\nu} & 0 \\
        0 & Y_R^{\ell} 
    \end{smallmatrix}\right)
    B_{\mu\nu}\, ,
\end{eqnarray}
where
\begin{eqnarray}
    B_{\mu\nu} &=& \partial_\mu B_\nu - \partial_\nu B_\mu\, ,
    \\[2mm]
    A^a_{\mu\nu} &=& \partial_\mu A^a_\nu - \partial_\nu A^a_\mu - g \eps_{abc} A^b_\mu A^c_\nu\, .~~~~
\end{eqnarray}
We use standard hypercharge assignments for leptons
\begin{eqnarray} \label{Hypercharges}
    &&Y_L \ = \  -\frac{1}{2}\, ,\quad
    Y_R^\nu  \ = \  0\, ,\nonumber \\[2mm]
    &&Y_R^\ell \ = \  -1\, ,\quad
    Y_\Phi \ = \  \frac{1}{2}\, .
\end{eqnarray}

With these definitions, the initial fermionic action~\eqref{ActionFerm} reproduces the standard ``Dirac'' part of the electroweak Lagrangian plus the Yukawa coupling terms (see Appendix~\ref{app:Actions}).
The remaining terms of the electroweak Lagrangian are induced by fermionic quantum fluctuations. They are given by the quantities~\eqref{G2nonab} and \eqref{G4nonab}, which in the present case reduce to (see Appendix~\ref{app:Elweak} for details)
\begin{align} \label{G2elweakone}
    \Gamma_2 \ = \  - 2\Lambda^2 \int\!\frac{d^4x}{(4\pi)^2} (h_\nu^2 \ + \  h_\ell^2) \Phi^\dag \Phi\, ,
\end{align}
and (the topological term omitted)
\begin{eqnarray} \label{G4elweakone}
    \Gamma_4 &=& \ln\frac{\Lambda}{\mu} \int\!\frac{d^4x}{(4\pi)^2} 
    \Big[ \frac{1}{6} g^2 A^a_{\mu\nu} A^a_{\mu\nu} 
    \nonumber\\[2mm]
    &&+ \ \frac{1}{3} {g'}^2 (2 Y_L^2 + {Y_R^{\nu}}^2 + {Y_R^{\ell}}^2) B_{\mu\nu} B_{\mu\nu} 
    \nonumber\\[2mm]
    &&+ \ 2 (h_\nu^2 + h_\ell^2) (D_\mu \Phi)^\dag (D_\mu \Phi)
    \nonumber\\[2mm]
    &&+ \ 2 (h_\nu^4 + h_\ell^4) (\Phi^\dag \Phi)^2 
    \Big]\, ,
\end{eqnarray}
where
\begin{equation}
D_\mu \Phi \ = \  \partial_\mu \Phi + i g A^a_\mu \frac{\tau^a}{2} \Phi + i g' Y_\Phi B_\mu \Phi\, .
\end{equation}

Adopting the hypercharge assignments~\eqref{Hypercharges}, and comparing the induced action to the standard form of the Euclidean electroweak action (see \cite[Ch.\,20.1]{ZinnJustin} and \cite[Ch.\,6.4]{Horejsi})
\begin{eqnarray} \label{StElweak}
    &&\mbox{\hspace{-11mm}}\int\!d^4x \Big[ 
    \frac{1}{4} A^a_{\mu\nu} A^a_{\mu\nu} + \frac{1}{4} B_{\mu\nu} B_{\mu\nu}
    \nonumber\\[2mm]
    &&\mbox{\hspace{-9mm}}+ (D_\mu \Phi)^\dag (D_\mu \Phi) - \lambda v^2 \Phi^\dag \Phi
    + \lambda (\Phi^\dag \Phi)^2
    \Big] ,~~
\end{eqnarray}
we obtain the following relations between the standard prefactors, and the induced prefactors (parametrized by the Yukawa couplings $h_\nu$, $h_\ell$, the gauge couplings $g$, $g'$, and the regulators $\mu$, $\Lambda$):
\begin{eqnarray} \label{ParamsOnegen}
    \lambda v^2 &=& \frac{2}{(4\pi)^2} \Lambda^2 (h_\nu^2 + h_\ell^2)\, ,
    \\[2mm]
    1 &=& \frac{2}{(4\pi)^2} (h_\nu^2 + h_\ell^2) \ln \frac{\Lambda}{\mu}\, ,
    \\[2mm]
    \lambda &=& \frac{2}{(4\pi)^2} (h_\nu^4 + h_\ell^4) \ln \frac{\Lambda}{\mu}\, ,
    \\[2mm]
    \frac{1}{4} &=& \frac{1}{(4\pi)^2} \frac{1}{6} g^2 \ln \frac{\Lambda}{\mu}\, ,
    \\[2mm]
    \frac{1}{4} &=& \frac{1}{(4\pi)^2} \frac{1}{2} {g'}^2 \ln \frac{\Lambda}{\mu}\, .
\end{eqnarray}
If we neglect the neutrino mass ($h_\nu = 0$), and eliminate the factor
$\ln \frac{\Lambda}{\mu}$, we arrive at simple relations
\begin{align} \label{ParamsElimOnegen}
    g^2 = 3 {g'}^2
    ,\qquad\text{and}\qquad
    g^2 = 3 \lambda\, ,
\end{align}
that do not depend on the values of the regulators $\mu$ and $\Lambda$.
Note, however, that the same equations also fix the Yukawa coupling,
$h_\ell^2 = \lambda$, and hence relate the lepton mass
$m_\ell = \frac{v}{\sqrt{2}} h_\ell$ to the Higgs boson mass,
$m_H = 2 m_\ell$, in analogy with the Nambu--Jona-Lasinio model. 

For the weak mixing angle $\theta_W$, this yields
\begin{align} \label{WeakAngle}
    \sin^2 \theta_W
    \ = \ \frac{{g'}^2}{g^2 + {g'}^2}
     \ = \ \frac{1}{4} \, ,
\end{align}
(rather close to the experimental value $0.239$ \cite[Sec.\,10.2.4]{PDG2024}),
while for the $\lambda$ parameter of the Higgs potential, which is related to the Higgs boson mass by $\lambda = \frac{m^2_H}{2 v^2}$, we find
\begin{align} \label{lambdaonegen}
    \lambda 
    \ = \ {g'}^2
    \ = \  \frac{e^2}{\cos^2 \theta_W}
    \ = \  \frac{16\pi}{3} \alpha\,  ,
\end{align}
For $\alpha^{-1} = 137$ this gives the numerical value $\lambda \doteq 0.122$ (in rather good agreement with the experimental value $0.129$ \cite{PDG2024}).

Ramification of these results is derived in Appendix~\ref{app:Elweak}, where more generations (including possible mixing) are taken into account.

\section{Conclusion}
\label{sec:Conclusion}

In this article we discussed how quantum fluctuations of fermions,
coupled to initially non-dynamical bosonic fields $\mathcal{M}$ and
$\mathcal{A}_\mu$, generate the dynamics of these fields. This dynamics is
encoded in the fermionic determinant, i.e., in the effective action $\Gamma$.
That is, even if the bare kinetic terms of the bosons are zero, they are
induced by quantum fluctuations of the fermionic matter. Our starting point
was the fermionic action of Eq.~\eqref{ActionFerm}, which is quadratic in the
fermionic fields and contains no fermionic self-interactions. This differs
from, more conventional,  ``interacting fermions'' approaches, which regard the Higgs field as a
composite of fermions and rely on a four-fermion interaction~\cite{BHL1990}.

For a chiral gauge field $\mathcal{A}_\mu$, and in the regime of weak and
slowly varying bosonic fields, we obtained the Lagrangian of the non-Abelian Higgs model. The
parameters of the induced terms (i.e., the gauge and Higgs kinetic terms,
the Higgs potential, and the minimal coupling of the Higgs field to the gauge
field) are solely determined by the initial fermionic action, and  depend on the
UV and IR regulators. 
At leading logarithmic
order the cutoff drops out of the ratios of the induced
parameters, which then depend only on the content of the fermionic
sector, i.e., on all fermions considered, together with their Yukawa
couplings and gauge charges. 
For instance, the
weak mixing angle is given by the trace formula $\sin^2\theta_W =
\mathrm{Tr}\,T_3^2 / \mathrm{Tr}\,Q^2$, where the traces run over all chiral
fermions and $T_3$ and $Q$ are the weak isospin and the electric charge, respectively, and
the Higgs quartic coupling is given by $\lambda=\sum_f h_f^4 / \sum_f h_f^2$,
which reduces to the conventional Nambu--Jona-Lasinio relation $m_H = 2 m_f$ when a single
fermion dominates.

These results are perhaps best interpreted in the spirit of effective field theory~\cite{Wilson1974,Weinberg1979}. In particular, the induced relations are not predictions for the low-energy couplings. Rather, they are conditions that the couplings must satisfy at the cutoff scale, where the bosons have no dynamics of their own. As in other compositeness scenarios, see, e.g.,~\cite{BHL1990}, the couplings must be evolved down to low energies by the renormalization group before a precise comparison with experiment can be made. For the electroweak theory with one generation of leptons, the induced values $\sin^2\theta_W = 1/4$ and $\lambda = 16\pi\alpha/3 \simeq 0.12$ nevertheless turn out to be surprisingly close to the experimental values of $0.24$ and $0.13$, respectively~\cite{PDG2024}. We regard this agreement as a consistency check of the mechanism rather than as a precision prediction. It should be stressed that for $n$ generations, $\sin^2\theta_W = 1/4$ persists, whereas $\lambda$ depends on the mass hierarchy and can be up to $n$ times larger, leading to a worsening of the agreement. Including a complete generation with quarks (which we have neglected here, together with the strong interactions) gives $\sin^2\theta_W = 3/8$, the value familiar from grand unification~\cite{GeorgiGlashow1974}. As in grand-unified scenarios, this value should be understood as a condition at the cutoff scale, which must be followed by renormalization-group running to low energies.

A distinct feature of the induced-dynamics viewpoint is that the bosonic
fields are regarded as {\em classical}. They are classical functions that
characterize the background in which the fermions live, and there seems
to be no a priori reason to quantize them. We note, however, that the full
induced action $\Gamma$, given by Eq.~\eqref{Gamma}, is a highly nontrivial
(nonlinear and potentially nonlocal) functional of the background fields.
It reproduces the usual kinetic terms only at the lowest orders of the heat
kernel expansion, i.e., for weak and slowly varying fields. It is therefore
conceivable that effects that are usually attributed to the quantum nature of the
bosonic fields are, at least partially, encoded in the higher-order terms. 
This question is also reminiscent of the preceding discussion of renormalization-group running, since the running below the cutoff depends on which fields are allowed to fluctuate there.

Coupling the fermions in the action~\eqref{ActionFerm} to a curved
background metric generates the Einstein--Hilbert gravitational
dynamics~\cite{Chaichian2019} (plus higher-order corrections). We note that the same
heat-kernel coefficients underlie the spectral action of Chamseddine and
Connes~\cite{ChamseddineConnes1997}. Here, however, the bosonic action
follows from the fermionic determinant, and no input beyond the field
content, the chiral charges and the Yukawa couplings of the fermions is
used. 
Taken together with the findings of this article, these considerations make it tempting to envisage the world at its fundamental level as consisting of quantized fermionic fields living in a background of classical bosonic fields --- the gravitational field, the Higgs field, the electroweak gauge fields ($\gamma$, $W^\pm$, and $Z$), and the gluon fields of the strong interaction --- which acquire their dynamics through the quantum ``back-reaction'' of the fermions. A fully coherent model along these lines, however, remains a subject for further development. A research along these lines is presently in progress.


\appendix

\section{Integral formulas}
\label{app:sInt}

For $\mu^2>0$ and real $n$, the proper-time integral can be expressed in terms of
the upper incomplete $\Gamma$ function \cite[p.\,252]{BenderOrszag}:
\begin{align}
\int_{\Lambda^{-2}}^\infty \frac{ds}{s}\, e^{-s \mu^2} s^n
\ = \ \frac{1}{\mu^{2n}}\, \Gamma\Big(n,\frac{\mu^2}{\Lambda^2}\Big) .
\end{align}
Useful small-$z$ expansions are
\begin{align}
\Gamma(0,z) \ = \ -\ln z - \gamma + \mathcal{O}(z) ,
\end{align}
where $\gamma \approx 0.5772$ is the Euler--Mascheroni constant, and
\begin{eqnarray}
&&z^N \Gamma(-N,z) \ = \ \frac{1}{N} \ + \  \mathcal{O}(z\ln z)\, , \nonumber \\[2mm]
&&(N \ = \ 1,2,\ldots)\, ,
\end{eqnarray}
where for $N\geq 2$ the remainder is in fact $\mathcal{O}(z)$.

\section{Identities involving $\gamma$-matrices}
\label{app:Gamma}

We work in four dimensions, with $\gamma_5=-\gamma_1\gamma_2\gamma_3\gamma_4$,
$\tilde{\sigma}_{\mu\nu}=\tfrac12[\gamma_\mu,\gamma_\nu]$ and $\eps_{1234}=1$,
and denote by $\tr_S(\cdot)$ the trace over spinor space, so that $\tr_S\mathbbm{1}=4$.
The following trace identities \cite[Sec.\,A8.3]{ZinnJustin} are used in our calculations:
\begin{eqnarray}
	&&\mbox{\hspace{-5mm}}\tr_S \gamma_\mu
	= \tr_S \tilde{\sigma}_{\mu\nu}
	= \tr_S (\gamma_\mu \gamma_5)
	= \tr_S \gamma_5
	= 0\, ,
	\nonumber\\[2mm]
	&&\mbox{\hspace{-5mm}}\tr_S(\gamma_\mu \gamma_\nu \gamma_\rho \gamma_\sigma)
	= 4(\delta_{\mu\nu}\delta_{\rho\sigma} - \delta_{\mu\rho}\delta_{\nu\sigma} + \delta_{\mu\sigma}\delta_{\nu\rho})\, ,
	\nonumber\\[2mm]
	&&\mbox{\hspace{-5mm}}\tr_S(\gamma_\mu \gamma_\nu \gamma_\rho \gamma_\sigma \gamma_5)
	= -4\eps_{\mu\nu\rho\sigma}\, .
\end{eqnarray}
They imply
\begin{eqnarray}
	&&\tr_S(\tilde{\sigma}_{\mu\nu} \tilde{\sigma}_{\rho\sigma})
	\ = \ 4(\delta_{\mu\sigma}\delta_{\nu\rho} - \delta_{\mu\rho}\delta_{\nu\sigma})\, ,
	\nonumber\\[2mm]
	&&\tr_S(\tilde{\sigma}_{\mu\nu} \tilde{\sigma}_{\rho\sigma} \gamma_5)
	\ = \ -4\eps_{\mu\nu\rho\sigma}\, .
\end{eqnarray}

\section{Induced electrodynamics}
\label{app:IndEM}

Let us simplify the scenario of Section~\ref{sec:AbHiggs}, Eq.~\eqref{AbHiggsDef}, and replace the scalar field by a constant mass, $M(x) = m$. Assuming also that $q_L = q_R = q$, the initial action~\eqref{ActionFerm} reduces to that of a Dirac fermion with mass $m$ and electric charge $q$, coupled to an external electromagnetic field $A_\mu$ \cite[Sec.\,18.2]{ZinnJustin}:
\begin{eqnarray}
S^{EM}
\ &=& \  -\int\!d^4x \, \bar{\psi} (\slashed{\mathcal{D}} \ + \  m) \psi\, 
,\nonumber \\[2mm]
\mathcal{D}_\mu \ &=& \  \partial_\mu \ + \ i q A_\mu\,  .
\end{eqnarray}
This action is no longer chiral and contains only one background field, $A_\mu$. 

To find the induced action, it is convenient to return to the operator $D$ in Eq.~\eqref{LaplaceType} and observe that 
\begin{equation} \label{EpartEM}
E \ = \  \frac{1}{2} \tilde{\sigma}_{\mu\nu} i q F_{\mu\nu} \ - \  m^2\,  .
\end{equation}
When calculating the induced action according to Eq.~\eqref{GammaHeatKernel}, we may then pull the $m^2$ term out of the trace, where it plays the role of the IR regulator ($\mu^2 \to m^2$). Adapting the results of Sec.~\ref{sec:AbHiggs}, we find
\begin{eqnarray} \label{GammaEM}
    \Gamma_2^{EM} &=& 0 ,
    \nonumber\\[2mm]
    \Gamma_4^{EM} &=& \frac{2}{3} q^2 \ln\frac{\Lambda}{m} \int\!\frac{d^4x}{(4\pi)^2}
    F_{\mu\nu} F_{\mu\nu}\, .~~~~~
\end{eqnarray}
The induced term $\Gamma_4^{EM}$ provides a kinetic term for the originally non-dynamical external electromagnetic field.
The sum $S^{EM} + \Gamma_4^{EM}$ coincides with the standard (Euclidean) action of quantum electrodynamics if the prefactor of the gauge kinetic term equals $\frac{1}{4}$, i.e., if
\begin{equation}
e^2
\ = \  \frac{6 \pi^2}{Q^2 \ln\frac{\Lambda}{m}}\,  ,
\end{equation}
where $e$ is the induced dimensionless elementary charge ($q = e Q$). For a UV cutoff of the order of the Planck mass, $\Lambda \sim 10^{19}~\text{GeV}$, and with the charged fermion taken to be the electron, we obtain $e \approx 1.07$, in agreement with Ref.~\cite{Zeldovich1967}. 
With a single charged field, the induced value of the elementary charge is thus considerably larger than its experimental value, $e \approx 0.303$.

When several independent fermions (with flavours $f$) are present, their contributions to both the initial and the induced action add up. 
For the $24$ fermionic fields of the Standard Model --- 6 quarks (each in three colours) and 6 leptons --- one obtains
\begin{equation}
e
\ = \  \sqrt{ \frac{6 \pi^2}{\sum_f Q_f^2 \ln\frac{\Lambda}{m_f}} }
\ \approx \  0.404\,  .
\end{equation}

\section{Standard form of the fermionic action}
\label{app:Actions}

We denote the chiral components of the fermionic field by
$\psi_L = P_- \psi$ and $\psi_R = P_+ \psi$, with $P_\pm=\tfrac12(1\pm\gamma_5)$,
so that $\bar{\psi}_L = \bar{\psi} P_+$ and $\bar{\psi}_R = \bar{\psi} P_-$.
Hermitian conjugation is defined through the correspondence
$\bar{\psi} \leftrightarrow -\psi^\dagger \gamma_4$ \cite[Sec.\,8.1.1]{ZinnJustin}.
With the definitions~\eqref{MAmu}, the fermionic action~\eqref{ActionFerm} takes the form
\begin{widetext}
\begin{eqnarray} \label{ActionFerm2}
S \ = \ -\int\! d^4x \Big[\,
 \bar{\psi}_L M \psi_R \ + \  \text{h.c.}
 \ + \  \bar{\psi}_L \gamma_\mu (\partial_\mu + \mathcal{A}_\mu^L) \psi_L
 \ + \ \bar{\psi}_R \gamma_\mu (\partial_\mu 
  + \
   \mathcal{A}_\mu^R) \psi_R
\Big]\, .
\end{eqnarray}
For the specific choice of $M$ in Eq.~\eqref{Melweak}, the Yukawa term reads
\begin{eqnarray}
\bar{\psi}_L M \psi_R \  +\  \text{h.c.}
\ = \ h_\nu\, \bar{\psi}_L \tilde{\Phi}\, \nu_R \ + \  h_\ell\, \bar{\psi}_L \Phi\, \ell_R \ + \  \text{h.c.}\, ,
\end{eqnarray}
where $\tilde{\Phi} = i\sigma_2 \Phi^*$. Hence, with the gauge field of Eq.~\eqref{Aelweak},
the action~\eqref{ActionFerm2} is the Euclidean form of the fermionic part of the
electroweak action \cite{Horejsi,ZinnJustin}, extended by right-handed neutrinos.
\end{widetext}

\section{Electroweak theory calculations}
\label{app:Elweak}

We consider a general setup with $n$ generations of leptons, and
\begin{align}
    M \ = \  \begin{pmatrix}
        \tilde{\Phi} \otimes \tilde{Y} & \Phi \otimes Y 
    \end{pmatrix}\, ,
\end{align}
where $\tilde{Y}$ and $Y$ are generic $n \times n$ matrices of Yukawa couplings for neutrinos and charged leptons, respectively. They can always be diagonalized by a biunitary transformation \cite[Ch.\,7.4]{Horejsi} $Y = U^\dag H V$ (and analogously for $\tilde{Y}$).

Calculation of the flavour traces $\tr_F(.)$ involving $M$ in Eqs.~\eqref{G2nonab} and \eqref{G4nonab} is enabled by the formulas
$\tilde{\Phi}^\dag \tilde{\Phi} = \Phi^\dag \Phi$, and $\Phi^\dag \tilde{\Phi} = 0$. We obtain
\begin{eqnarray}
    &&\tr_F(M^\dag M) 
     \ = \  \eta_2 \, \Phi^\dag \Phi\, ,
    \nonumber\\[2mm]
    &&\tr_F\big((M^\dag M)^2\big)
    \ = \ \eta_4 \, (\Phi^\dag \Phi)^2\, ,
\end{eqnarray}
where
\begin{eqnarray}
    \eta_2 &=& \tr(H^\dag H) + \tr(\tilde{H}^\dag \tilde{H})
    \nonumber \\[2mm] &=&  \sum_f h_f^2\, ,
    \\[2mm]
    \eta_4 &=& \tr\big((H^\dag H)^2\big) + \tr\big((\tilde{H}^\dag \tilde{H})^2\big)
    \nonumber \\[2mm]&=& \sum_f h_f^4\, ,
\end{eqnarray}
are sums over leptonic flavours that are independent of generation mixing. The parameters $h_f$ are diagonal entries of the matrices $H$ and $\tilde{H}$, and they are related to the leptons' masses by the formula $h_f = \sqrt{2}\, \frac{m_f}{v}$.

The field intensities corresponding to the gauge potentials~\eqref{Aelweak} contribute (for $n$ generations) the terms
\begin{eqnarray}
    \tr_F(\mathcal{F}^L_{\mu\nu} \mathcal{F}^L_{\rho\sigma})
    &=& - \ n {g'}^2 2 Y_L^2 B_{\mu\nu} B_{\rho\sigma}
    \nonumber\\[2mm]
    &&- \ n \frac{g^2}{2} A^a_{\mu\nu} A^a_{\rho\sigma}\, ,
    \\[2mm]
    \tr_F(\mathcal{F}^R_{\mu\nu} \mathcal{F}^R_{\rho\sigma})
    &=& - n {g'}^2 ({Y_R^{\nu}}^2 + {Y_R^{\ell}}^2) B_{\mu\nu} B_{\rho\sigma}\, .\nonumber\\[2mm]
\end{eqnarray}
The covariant derivative~\eqref{CovDerNonab} takes the form
\begin{eqnarray}
    D_\mu M &=& \partial_\mu M + i g A^a_\mu \frac{\tau^a}{2} M 
    \nonumber\\[2mm]
    &&\mbox{\hspace{-8mm}}+ \ i g' B_\mu
    \begin{pmatrix}
        h_\nu (Y_L - Y_R^\nu) \tilde{\Phi} & h_\ell (Y_L - Y_R^\ell) \Phi
    \end{pmatrix} 
    \nonumber\\[2mm]
    &=& \ \begin{pmatrix}
        h_\nu D_\mu \tilde{\Phi} & h_\ell D_\mu \Phi
    \end{pmatrix}\, ,
\end{eqnarray}
where (using the fact that Eq.~\eqref{Hypercharges} implies $Y_L - Y_R^\ell = -(Y_L - Y_R^\nu) = Y_\Phi$)
\begin{eqnarray}
    D_\mu \Phi &=& \partial_\mu \Phi \ + \ i g A^a_\mu \frac{\tau^a}{2} \Phi \ + \  i g' Y_\Phi B_\mu \Phi\, ,
    \nonumber\\[2mm]
    D_\mu \tilde{\Phi} &=& \partial_\mu \tilde{\Phi} \ + \ i g A^a_\mu \frac{\tau^a}{2} \tilde{\Phi} \  -\  i g' Y_\Phi B_\mu \tilde{\Phi}
    \nonumber\\[2mm]
    &=& i\tau^2 (D_\mu \Phi)^*\, .
\end{eqnarray}
Thus, we obtain
\begin{eqnarray}
    &&\mbox{\hspace{-10mm}}\tr_F\big((D_\mu M)^\dag (D_\mu M)\big)
    \nonumber \\[2mm] 
    &&= \  \eta_2 \, (D_\mu \Phi)^\dag (D_\mu \Phi)\,  .
\end{eqnarray}

Plugging the calculated traces to formulas~\eqref{G2nonab} and \eqref{G4nonab}, we obtain the expressions~\eqref{G2elweakone} and \eqref{G4elweakone} for the case of one generation, and their straightforward modification for $n$ generations. In the latter case, the ensuing relations between induced and standard prefactors read
\begin{subequations} \label{ParamsAllpart}
\begin{eqnarray}
    \lambda v^2 &=& \frac{2}{(4\pi)^2} \Lambda^2 \eta_2\, ,
    \\[2mm]
    1 &=& \frac{2}{(4\pi)^2} \eta_2 \ln \frac{\Lambda}{\mu}\ ,
    \\[2mm]
    \lambda &=& \frac{2}{(4\pi)^2} \eta_4 \ln \frac{\Lambda}{\mu}\, ,
    \\[2mm]
    \frac{1}{4} &=& \frac{n}{(4\pi)^2} \frac{1}{6} g^2 \ln \frac{\Lambda}{\mu}\, ,
    \\[2mm]
    \frac{1}{4} &=& \frac{n}{(4\pi)^2} \frac{1}{2} {g'}^2 \ln \frac{\Lambda}{\mu}\, ,
\end{eqnarray}
\end{subequations}
and reduce to Eqs.~\eqref{ParamsOnegen} for one generation.
Eqs.~\eqref{ParamsElimOnegen} take the form
\begin{eqnarray} \label{ParamsElimngen}
    g^2 \ = \  3 {g'}^2\, 
    ,\;\;\;
    g^2 \ = \  \frac{3}{n} \eta_2\, 
    ,\;\;\;
    \lambda \ = \  \frac{\eta_4}{\eta_2}\, .~~~~
\end{eqnarray}  
The first relation gives again $\sin^2 \theta_W  = \frac{1}{4}$ (as in the case of one generation, Eq.~\eqref{WeakAngle}), and the other two can be combined to yield
\begin{equation}
\lambda
\ = \  n \frac{\eta_4}{\eta_2^2} {g'}^2\, .
\end{equation}
This would coincide with the single-generation $\lambda$ from Eq.~\eqref{lambdaonegen} if charged leptons had comparable masses (and the masses of the neutrinos were negligible). However, if one lepton mass dominates the others (which is the case of the $\tau$ particle in the Standard model), then $\lambda$ for $n$ generations is $n$ times greater than the single-generation $\lambda$.


\end{document}